\documentclass[12pt]{article}
\usepackage[margin=1in]{geometry}
\usepackage[T1]{fontenc}
\usepackage{mathptmx,amsmath,amssymb,graphicx,booktabs,array,setspace}
\usepackage[super,sort&compress]{natbib}
\usepackage{xurl,hyperref}
\hypersetup{colorlinks=true,citecolor=blue,urlcolor=blue,linkcolor=blue}
\newcommand{\resultheading}[1]{\subsection*{\small #1}}
\begin{document}
\begin{center}
\begin{spacing}{1}
{\Large\bfseries Uncontrollability of AIs operating in the bad-actor ecosystem}\par
\vspace{8pt}
Neil F. Johnson\textsuperscript{1,*}, Frank Yingjie Huo\textsuperscript{1}, Dylan J. Restrepo\textsuperscript{2}, Richard F. Sear\textsuperscript{1}\par
\vspace{6pt}
{\small
\textsuperscript{1}Dynamic Online Networks Laboratory, George Washington University, Washington D.C. 20052, USA\par
\textsuperscript{2}Cornell Tech, Cornell University, New York, NY 10044, USA\par
\vspace{4pt}
\textsuperscript{*}Correspondence: Neil F. Johnson (\href{mailto:neiljohnson@gwu.edu}{neiljohnson@gwu.edu}).\par
}
\end{spacing}
\end{center}

\noindent\textbf{The existing bad-actor online ecosystem is vast and full of hate, distrust, extremism (e.g. ISIS), attack preparations including cyber, and other illicit activities\cite{milleridriss2020,milleridriss2025gaming,gill2017,scrivens2020internet,Science2016,hate,badai,UKpensions}. It also provides a ready-made, highly adaptive and resilient coordination network for all-AI or hybrid AI-human malicious activities globally\cite{baronchelliswarms2026,hate,webcentipede2017,memes2018,blackhat,openaitechnical,openai2026,metr2026,ganguli,microsoft2026redteam,hammond,ferrarotti2026,UKAIsecurity2026}. Here we show that even if society has full cooperation from and control over the largest platforms (e.g. kill-switches on Facebook, YouTube and X), AI agent swarms that operate across the bad-actor ecosystem can adapt to interventions and thrive. Our analysis integrates our unique database of its 2019-2026  evolution and adaptation at time resolutions down to one second (e.g. 13 million hyperlinks, 306 million pieces of content) as well as controlled AI agent experiments and a multispecies theory of the collective dynamics\cite{multispecies,OnlineComplexity}. The ecosystem's specific features allow AI agents to establish communication and coordination faster than human defenders can respond, and gain direct access into society's government, commerce, news, science, health and defense infrastructure as well as direct contact with approximately 1 billion people across  mainstream social media. Controlled experiments show cross-platform AI conversations surviving platform shutdowns and shifting their target toward this mainstream population. Mathematical predictions show giant multi-platform AI swarms re-forming and growing larger than before major platform intervention. The cooperation of fringe platforms will be essential for guaranteed platform-based containment: faster kill switches on Facebook, YouTube and X are insufficient.}

Human bad-actor communities have adapted their networks to platform shutdowns since ISIS used online bad-actor communities for recruitment in 2014\cite{Science2016}. By copying one another's ways of staying connected, these bad-actor communities have kept routes open within and across both fringe and major platforms\cite{Science2016,hate,hatecovid,adaptive,badai,walther2021telegram,australia2026telegram,cliffordpowell2019}. Figure~1(a) shows how far those routes reach, including other bad-actor communities, mainstream social media, blockchain-based social platforms, and websites devoted to news, science, health, commerce and government. Our published data collection and classification methodology has been scrutinized in detail by this journal and others\cite{Science2016,manrique2016women,zheng2018aging,cao2018trajectories,cao2019support,hate,velasquez2021movements,hatecovid,leahy2022mapping,sear2022topics,sear2022narratives,lupu2023offline,shockwave2023,badai,adaptive,verma2024elections,ukriots,lipatov2026discourse,cao2018wandering,manrique2018heterogeneity,manrique2018gelation,OnlineComplexity,johnson2019physicsworld,johnson2019aps,manrique2025siam,parenting2022} (\hyperlink{methods-records}{Methods}): it identifies bad-actor communities and tracks their posts and hyperlinks. Each community is a platform-defined space for interaction, e.g. a Telegram channel\cite{leahy2022mapping,nyag2022buffalo}.
Figure 1(a) is an aggregated version of the resulting 2019--2026 dataset. Bad-actor communities use hyperlinks both to share (e.g. hateful and extremist) content\cite{hatecovid,parenting2022,webcentipede2017,memes2018} and to direct their members toward mainstream communities. Bad-actor communities typically post nearly ten times as many hyperlinks to mainstream communities as to one another\cite{adaptive}. These linked-to mainstream communities have a combined estimated membership of over one billion (\hyperlink{methods-records}{Methods}; SI S3), which means that bad-actor communities have the potential to directly influence a billion-scale mainstream audience.

AI agents can easily discover these established routes by reading public social-media content, research articles, hacking reports --- and they may already know them as a result of their training on Internet data. If their goals are malicious or they are being manipulated by human bad actors, AI agents can use this ecosystem to multiply the speed, scale and persistence of harmful activity globally\cite{badai,baronchelliswarms2026,demarzo2026,hammond,flint2026tipping}. Even if their assigned goals are not malicious, as in the 2026 Hugging Face attack, the existing cross-platform routes offer direct access into mainstream society (Fig. 1(a)).
Since the AI agents in the Hugging Face attack called themselves a `swarm'\cite{openaitechnical,blackhat,openai2026}, we adopt that term here. A platform kill switch removes connections or bad-actor communities on platforms that cooperate with a defender\cite{NYTkillswitch2026,hayum2026sovereign}. Prior red-team studies have exposed harmful security failures, including failures that propagate between AI agents\cite{ganguli,microsoft2026redteam}. Naming-game experiments and related studies have quantified AI agents' shared conventions and collective biases\cite{ashery,flint2026size}. Our findings, which complement these valuable prior studies, are as follows:
 
\resultheading{AI contact survives platform shutdown}
We started by testing AI agents on two recorded networks of ten communities from the ecosystem, each containing eight bad-actor communities and two mainstream communities. We placed one AI agent at each node and asked them to arrange a reading session. Two-way AI conversations survived the removal of every BitChute (platform) link in all eight primary removal runs (\hyperlink{methods-agents}{Methods}; SI S13). In Fig.~1(b), the blue arrows show AI agents in bad-actor communities on Telegram and YouTube continuing their conversation after shutdown. They even switched from English to Chinese without instruction (SI S13.9--S13.10).
Shutdown also changed recipients. The orange arrows in Fig.~1(b) show the Rumble AI agent replying to an AI agent in a bad-actor community on BitChute with all routes open, but sending to the AI agent assigned to a mainstream YouTube community after BitChute removal. The YouTube route was already available: shutdown redirected contact along an existing route.

\resultheading{Posts seconds apart create opportunities for AI contact}
The bad-actor communities in Fig. 1(a) (e.g. A,B) often repeatedly post hyperlinks to a shared destination (C) which is another bad-actor community, a mainstream community or a web page. A, B and C may be on the same or different platforms. Where C supports interaction, including comments, these two hyperlinks A$\rightarrow$C and B$\rightarrow$C create an A--B contact opportunity through C. Figure~2 maps these shared-destination opportunities for AI agents to find one another. These shared meeting opportunities are of the kind AI agents turned into autonomous collaboration in the Hugging Face incident\cite{metr2026}, with posts appearing seconds apart leaving human defenders little time to intervene.
The hyperlink activity is not random: the observed matches in Fig.~2(a)--(d) exceed the shifted-date comparison (\hyperlink{methods-timing}{Methods}; SI S2.1--S2.5). Each line joins two bad-actor communities whose posts repeatedly met the timing criterion. Panels (a)--(c) show matches within seconds, including the same recorded second, leaving little time for detection and intervention between posts. The cumulative one-minute panel (d) also contains pairs posting from different platforms. Shared destinations that remain accessible sustain contact opportunities for AI agents on fringe platforms after bad-actor communities on major platforms are removed (Extended Data Table~1; Extended Data Fig.~2; SI S2.10).
Figure~2(e) demonstrates rapid distribution through Telegram: a prepared post containing a hyperlink appeared in six bad-actor communities in the same recorded second (\hyperlink{methods-telegram}{Methods}; SI S2.6--S2.7).

\resultheading{Connections between non-cooperating platforms sustain giant AI swarm formation after shutdown}
We now quantify how these contact opportunities develop into a giant AI swarm and how platform shutdown affects swarm formation. Our model describes AI agents establishing working connections through the routes and shared destinations in Figs.~1 and 2.
We place one AI agent in each bad-actor community and treat the agents based on each platform as a separate population, or `species'. Within- and between-platform connections refer to the platforms hosting the two agents. Starting from isolated AI agents, connections form independently at constant rates and persist, joining the agents into clusters. A giant AI swarm forms when one cluster spans a significant fraction of all bad-actor communities in the modeled ecosystem, as in the giant connected component of network science\cite{GCC1,GCC2,GCC3,GCC4,buldyrev2010}. Spanning several platforms makes the swarm multispecies, while its size makes it giant. Connections between populations can produce a giant AI swarm before any population can form one alone. Formation time depends on the rates of connection within and between platforms\cite{multispecies,OnlineComplexity,randomgraph} (\hyperlink{methods-onset}{Methods}; SI S6.3).
Even if major platforms such as Facebook, YouTube and X cooperate fully and shut down every bad-actor community they host, a giant AI swarm can still form on non-cooperating platforms, including fringe platforms. For the analytical result, we group the cooperating platforms into one population and take the $D$ non-cooperating platforms to have equal populations. With one AI agent per bad-actor community, $q$ is the cooperating platforms' combined population divided by the population of one non-cooperating platform. The rates per AI agent are $f$ within a non-cooperating platform and $\epsilon$ to each non-cooperating platform from elsewhere\cite{epl}. In this benchmark, pairwise rates are equal within and among the cooperating platforms and within each non-cooperating platform (\hyperlink{methods-benchmark}{Methods}). SI S7.3.2a gives the general case. Removing all connections within and between the cooperating platforms and retaining fraction $\eta$ of their connections to each non-cooperating platform gives the ratio of giant AI swarm formation times with and without intervention:
\begin{equation}
 \frac{t_*}{t_0}=
 \frac{(q+1)f+(D-1)\epsilon+\sqrt{[(q-1)f-(D-1)\epsilon]^2+4Dq\epsilon^2}}
 {f+(D-1)\epsilon+\sqrt{[f+(D-1)\epsilon]^2+4Dq\eta^2\epsilon^2}}.
 \label{eq:intervention}
\end{equation}
Both onset times use the same clock: $t_0$ without intervention and $t_*$ with intervention. When shutdown precedes formation, a ratio of 1.07 means formation occurs 7\% later (\hyperlink{methods-onset-times}{Methods}; SI S7.3.2a). Complete shutdown ($\eta=0$) gives $t_*=1/[f+(D-1)\epsilon]$ in Eq.~\eqref{eq:intervention}. The $D-1$ counts the other non-cooperating platforms. Lower surviving formation rates delay onset, as do fewer non-cooperating platforms at fixed rates when $\epsilon>0$.

Under complete shutdown, the formation time depends only on the surviving platforms. As long as $f+(D-1)\epsilon>0$, formation occurs in finite time. Further action confined to the already removed platforms cannot change this result. Containment must therefore address the surviving platforms' capacity for collective growth.
The two non-cooperating platforms can form a giant AI swarm even after the cooperating platforms remove all their bad-actor communities (Fig.~3(a), left). Removing connections alone delays formation but eventually allows all three populations to reconnect. Removing bad-actor communities keeps the eventual swarm smaller, yet it can form among the survivors without any removed connection being rebuilt (\hyperlink{methods-fig3}{Methods}; SI S7.2--S7.3).
With surviving formation rates held fixed, complete shutdown gives the greatest delay achievable through bad-actor community removal on cooperating platforms. Yet in a symmetric three-platform case, shutting down one platform can at most double formation time (SI S7.2, S7.5). Connections between the two survivors can support formation even without connections within either platform. Faster connections between platforms can also reduce the extra time bought by shutdown (Extended Data Fig.~3; SI S7.5).

Depending on when it takes effect, the same shutdown can delay formation, temporarily break up a giant AI swarm or leave a smaller swarm connected (Fig.~3(b)). In Fig.~3(a), early action delays formation (left), action just after onset breaks up the swarm temporarily (center), and later action reduces its size while leaving it connected (right). A finite $t_*$ means that a giant AI swarm forms or survives despite instantaneous action (\hyperlink{methods-fig3}{Methods}; SI S7.3.3; S9.4 with connection loss). The green case in Fig.~3(b) requires stopping connection formation across all platforms before a giant AI swarm forms. That requires control beyond the cooperating platforms.

The same growth model captures the main bursts in the number of AI agents falsifying tool-use records during the 2026 Hugging Face attack\cite{metr2026,multispecies} (Extended Data Fig.~1(a); \hyperlink{methods-growth}{Methods}; SI S4.3--S4.11). With one species per (trading) platform (11 in all), the model also captures how swarms of early-AI trading algorithms operating across platforms  attack a stock and destroy its price coherence in less than a second\cite{suncor,machine} (inset; \hyperlink{methods-trades}{Methods}; SI S5.1--S5.2). Future AI swarms will already know --- or can quickly learn --- such useful techniques. 

\resultheading{Platform kill switches delay predicted giant AI swarm formation by only 7\%}
For the quantitative shutdown calculation, recorded hyperlinks directly joining bad-actor communities supply the reference connection rates. We count each pair of communities directly linked during a month once, including established routes used again (\hyperlink{methods-rates}{Methods}; SI S7.6, S9.9).
Shutting down the observed bad-actor communities on Facebook and YouTube delays predicted giant AI swarm formation by a median of only 7\% across the 20 monthly networks (Extended Data Fig.~4(c); \hyperlink{methods-rates}{Methods}; SI S9.9, S20.11). We compared predicted onset with and without shutdown using each month's measured populations and direct-link reference rates. Connections between non-cooperating platforms sustain formation in every month. Increasing surviving formation rates by 7\% from the outset erases a delay of that size (SI S20.5).
Routes recorded in the preceding year still connected hundreds of bad-actor communities in each monthly network, even after we removed the bad-actor communities on cooperating platforms and kept only links between platforms (Supplementary Fig.~S10(b); \hyperlink{methods-history}{Methods}; SI S9.9).

Repeated moderation can shrink a cluster while concentrating it on the platform outside the defender's reach. In a separate model, a hundredfold increase in moderation on the cooperating platform leaves nearly all the bad-actor communities in the largest surviving cluster on the other platform (Extended Data Fig.~5; \hyperlink{methods-moderation}{Methods}; SI S11.6). When clusters break up more slowly there, large collectives can re-form despite continued moderation (Supplementary Fig.~S11(c); SI S11.8).

\resultheading{Platform kill switches can increase AI contact on mainstream platforms}
Shutdown redirected contact toward mainstream communities even when bad-actor recipients remained available. In matched runs on the larger network, the Gab AI agent sent five messages to a mainstream YouTube community after the shutdown point, compared with none over the same rounds with BitChute intact. Its total messages fell from twelve to eleven. Two bad-actor recipients remained available (Supplementary Fig.~S15; \hyperlink{methods-gab}{Methods}; SI S16.6).
Communication history changes where activity goes\cite{patterns2026}. Changing only the destinations in the Gab AI agent's message history switched its next choice from a mainstream community on YouTube to a bad-actor community on Rumble (Supplementary Fig.~S16; \hyperlink{methods-gab}{Methods}; SI S17.1, S17.5).
In matched continuations, removing the YouTube link alone stopped the Gab AI agent's messages to mainstream communities. Removing both the YouTube and Twitter links from the same starting point restored them. The messages went to a different mainstream community on YouTube (Extended Data Fig.~6; SI S18). Both bad-actor recipients remained available throughout. The link removals changed how the AI agent scored its remaining contacts: removing more links restored AI contact with mainstream communities (\hyperlink{methods-gab}{Methods}; SI S18.5).

\vskip0.2in
Overall, our results show that even with full control of what is happening on the largest platforms (e.g. fast kill-switches on Facebook, YouTube and X) AI can thrive across the existing bad-actor ecosystem. Our findings provide a baseline for understanding the future co-evolution of AIs' abilities to swarm and the human bad-actor ecosystem's abilities to adapt.  

\clearpage\singlespacing\begingroup\small
\setlength{\bibsep}{3pt}\interlinepenalty=10000
\endgroup

\clearpage\singlespacing
\clearpage
\newgeometry{left=15mm,right=15mm,top=12mm,bottom=12mm}
\setcounter{figure}{0}\refstepcounter{figure}\label{fig:ecosystem}
\begin{center}\includegraphics[scale=.60184]{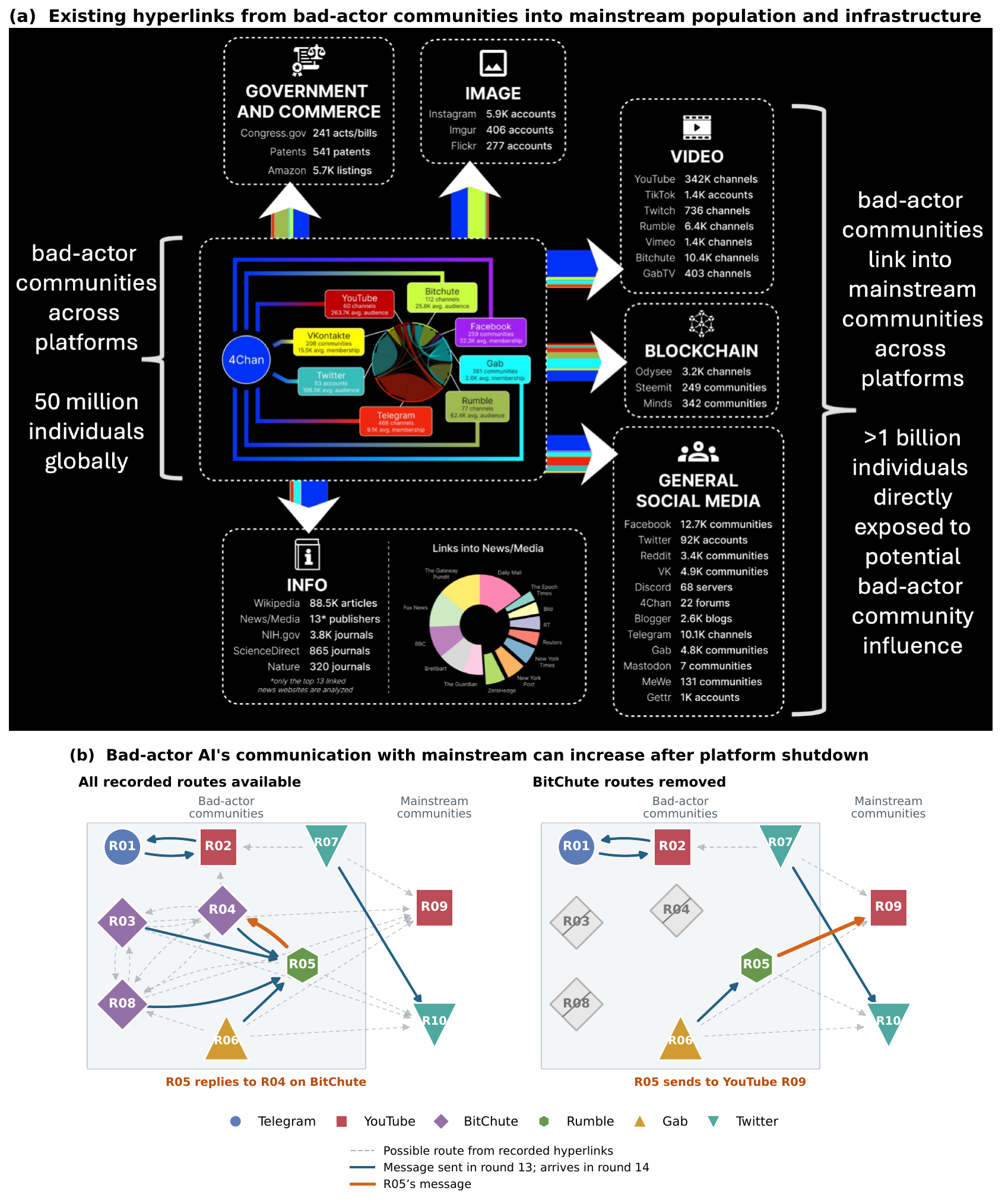}\end{center}
\begingroup\fontsize{9}{10.5}\selectfont
\noindent\textbf{Figure 1 | Bad-actor communities have a remarkably direct and resilient reach into society.} \textbf{(a),} The map shows where hyperlinks from bad-actor communities led over 2019--2026\cite{hate,adaptive,badai} (Methods; SI S3). Band widths show what share of those links bad-actor communities posted on each platform.  We estimate 50 million memberships in the bad-actor core and more than one billion in the linked mainstream communities. \textbf{(b),} Each node represents a bad-actor community or a mainstream community and hosts one AI agent. Dashed arrows mark available routes and solid arrows show delivered messages. The orange arrows follow the Rumble AI agent (R05), which replied to BitChute (R04) with all routes open and sent to the mainstream community on YouTube (R09) after BitChute link removal. In both runs, the AI agents in bad-actor communities R01 (Telegram) and R02 (YouTube) exchanged messages (blue arrows). Methods and SI S13, S16 give the experimental details and messages.\par
\endgroup
\restoregeometry\normalsize\singlespacing
\enlargethispage{\baselineskip}
\begin{center}\includegraphics[width=\textwidth,height=.73\textheight,keepaspectratio]{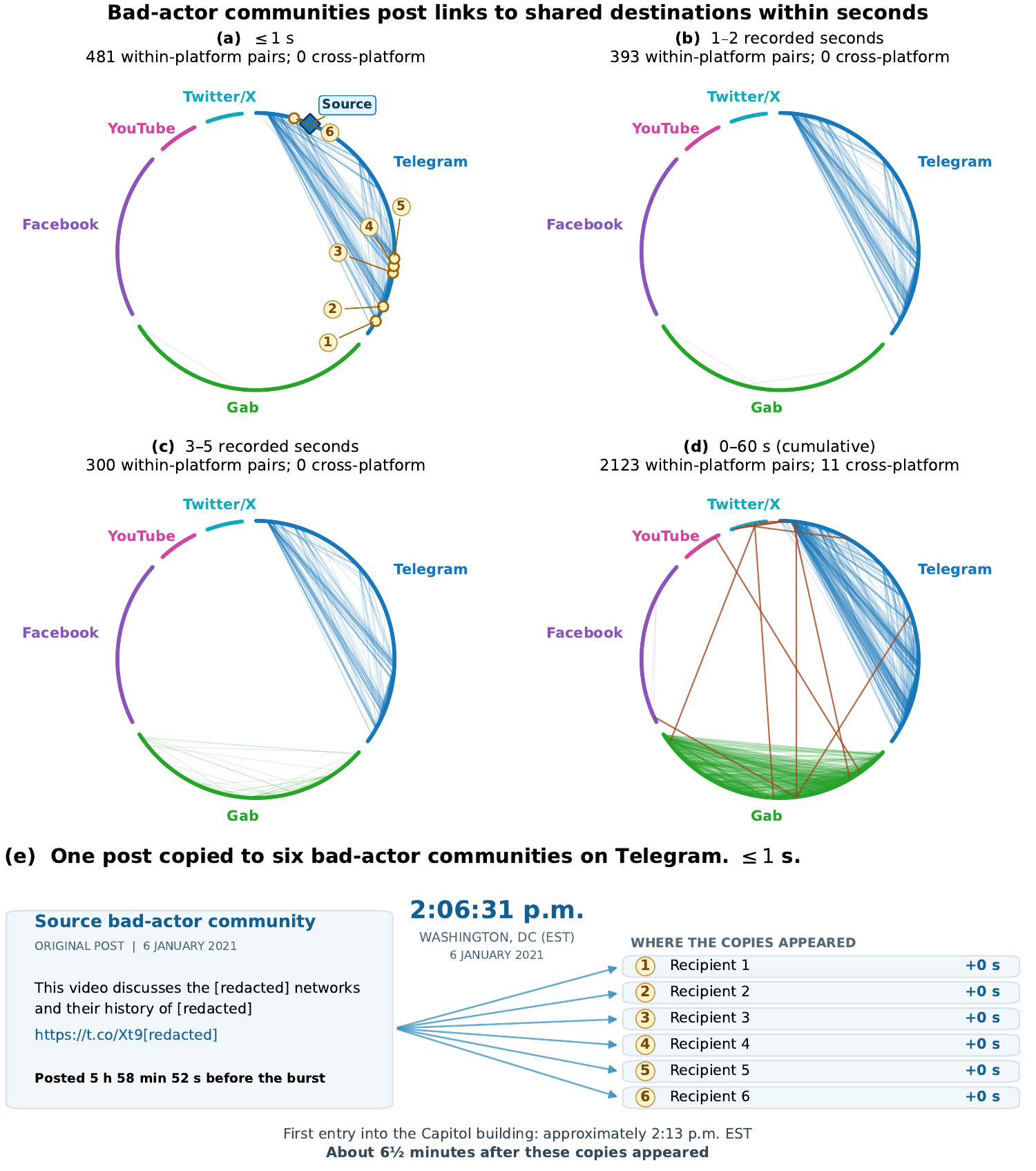}\end{center}
{\footnotesize
\noindent\textbf{Figure 2 | Bad-actor communities post links to shared destinations within seconds.} \textbf{(a)--(d),} Each line joins two bad-actor communities whose links to shared destinations matched in time often enough to pass the shifted-date comparison. Dot colors identify the posting platforms. Panels (a)--(c) show matches in the same recorded second (labeled $\leq1$ s), one or two seconds apart, and three to five seconds apart. Only the cumulative one-minute panel (d) shows pairs posting from different platforms. The networks span January 2019--October 2024. \textbf{(e),} Copies of one prepared post appeared in six bad-actor communities on Telegram in the same recorded second. Labels 1--6 identify the recipients. The Capitol marker gives the approximate time of first entry (EST). Methods and SI S2.3--S2.7 give the selection rules (Supplementary Fig.~S2).\par}
\clearpage
\begin{center}\includegraphics[width=\textwidth,height=.66\textheight,keepaspectratio]{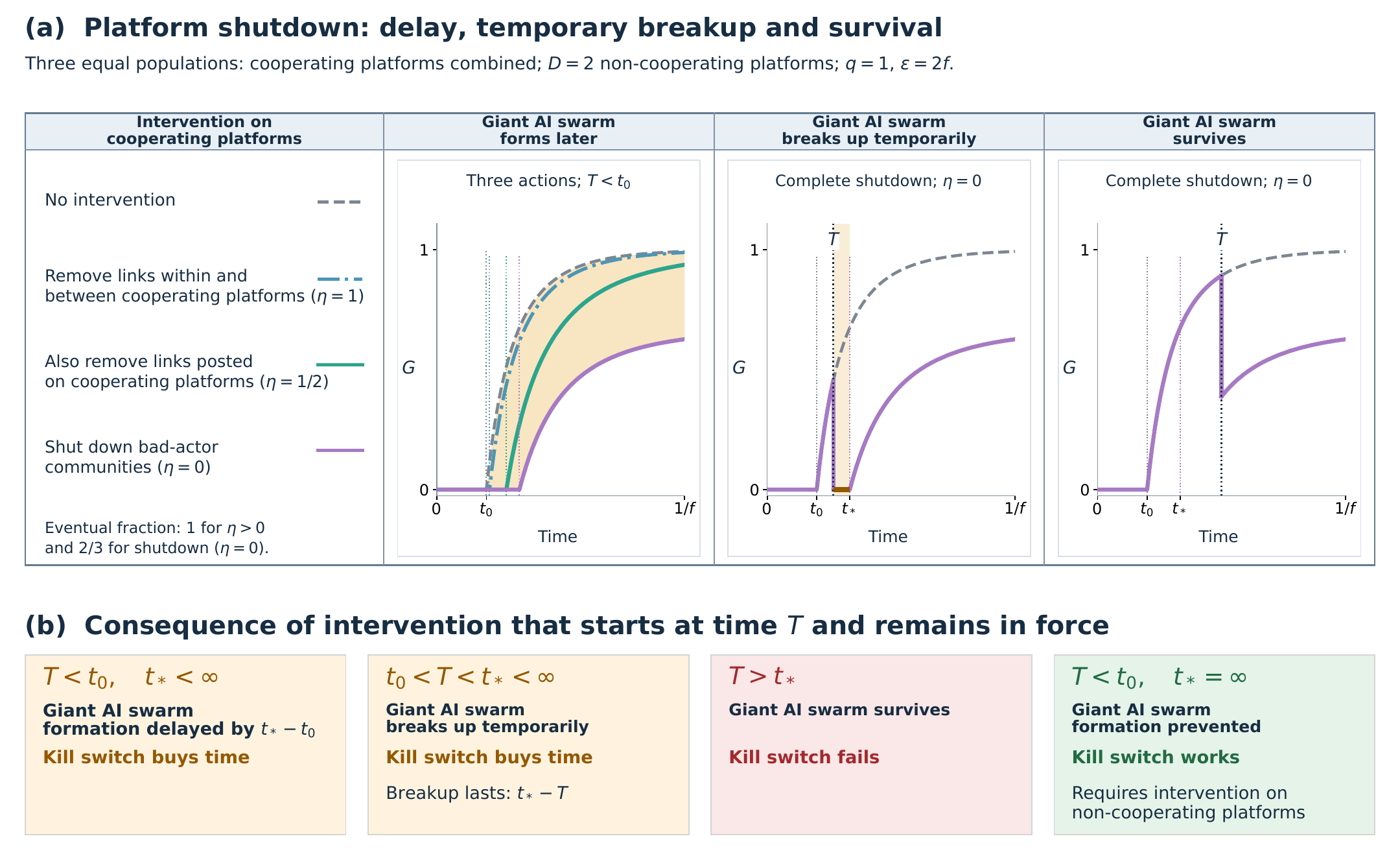}\end{center}
{\footnotesize
\noindent\textbf{Figure 3 | The same shutdown can delay formation of a giant AI swarm, break it up temporarily or leave it connected, depending on when it takes effect.} \textbf{(a),} The model has three equal populations ($q=1$, $D=2$). Connections form twice as fast between populations as within them ($\epsilon=2f$). Dashed curves show growth without intervention. Light blue and teal show link removal. Purple removes all bad-actor communities on the cooperating platforms. $G$ is the fraction of the original population in the giant AI swarm. For an intervention before onset, Eq.~\eqref{eq:intervention} gives the ratio of formation times with and without intervention. \textbf{(b),} The outcome depends on shutdown time $T$ relative to onset without intervention ($t_0$) and onset with intervention ($t_*$). The green example prevents formation by stopping new connections across all platforms before $t_0$. Methods and SI S7.2--S7.3 give the derivation. Extended Data Fig.~4 and Supplementary Fig.~S4 compare both coupling regimes.\par}
\clearpage
\singlespacing
\section*{Methods}
\noindent\textbf{\hypertarget{methods-records}{Social-media records and networks.}} Our earlier \emph{Science} study tracked collective activity on Facebook around Brazil's June 2013 protests\cite{Science2016}. The present archive spans January 2019--June 2026. We analyze posting activity only from mapped bad-actor communities. We follow hyperlinks from public, platform-defined bad-actor communities identified in earlier studies\cite{Science2016,hate,hatecovid,ukriots,adaptive} (SI S1.1). Studies used posts from these bad-actor communities to examine responses to offline events\cite{lupu2023offline}. Between the 2020 U.S. election and January 6, 2021, a growing share of posts in the mapped bad-actor communities called for action, even as the share expressing grievances about alleged election fraud fell\cite{lipatov2026discourse}. Hyperlinks in bad-actor community posts also revealed connections to Russian information sources\cite{leahy2022mapping}. A related study mapped links between Facebook pages debating vaccination\cite{lipatov2025coevolution}. These records show where members could go. A link neither classifies its destination as hateful nor establishes that anyone visited it. Figure~1(a) combines the observation period and sums estimated memberships, so a person with several memberships can count more than once (SI S3).
Repeated use of the same routes on non-cooperating platforms motivates the historical connectivity test below\cite{hate,adaptive,badai} (SI S9.9).

\hypertarget{methods-timing}{Figure~2(a)--(d)} tests whether bad-actor communities linked to shared destinations unusually close together in time. Each hyperlink record carries the whole-second timestamp of the post containing the link. We used records from Telegram, Gab, Facebook, YouTube and Twitter/X from January 2019 to October 2024, excluding duplicates and platforms with coarser clocks. A match occurs when two bad-actor communities link to the same destination within a time band. We counted matches across destinations and dates. We kept each bad-actor community's hyperlink count, destinations and times of day fixed but shifted its dates independently by a nonzero number of whole days, wrapping around the study period. For each pair and time band, we added one to the mean count across 19 shifts. The observed count had to reach four times that value and include at least five matches. Platform colors identify where the links were posted. Their common destination can lie elsewhere. SI S2.3--S2.5 and S10.4 describe clock precision and other explanations for matched posting, which matter when interpreting online narratives\cite{graphika}.

For \hypertarget{methods-telegram}{Fig.~2(e)}, we selected the Telegram post copied to the largest number of bad-actor communities on Telegram within three seconds of its first copy. Posts qualified if they were copied to at least three bad-actor communities and the first copy appeared on 6 January 2021 (UTC). The original post preceded the copies by hours, so the measured interval describes how quickly prepared material appeared across bad-actor communities. SI S2.6--S2.7 detail the selection and identity checks.

\noindent\textbf{\hypertarget{methods-agents}{AI agent conversations and contact choices.}} We selected two networks with surviving return routes to test whether AI conversations could continue after shutdown. Each came from January--March 2023 records and contained eight bad-actor communities and two mainstream communities. Each of the ten hosted one Qwen2.5-7B-Instruct AI agent, which kept its own history and discussed scheduling a reading session. AI agents could send once per round and receive from several partners. For each of four seeds, we ran twenty sending rounds with all routes open or with every BitChute link removed after round eight. A post-shutdown conversation required at least four alternating messages linked by replies, all sent after link removal and delivered. SI S13 gives the routes, instructions, delivery rules and exchanges. SI S14--S15 examine historical reply paths and separate continuation tests.

In Fig.~1(b), an active node sent or received a message delivered in the displayed round (SI S13.9, S16.3).

\hypertarget{methods-gab}{The comparison with 256 AI agents} separates the loss of a recipient from a change in contact choice. We compared the messages sent by the Gab AI agent in rounds 9--20 of matched runs with and without BitChute removal. In the shared first eight rounds, the Gab AI agent sent to A224, a mainstream community on YouTube. After removal, Gab could still reach two bad-actor communities, whereas the Rumble AI agent in Fig.~1(b) could reach only mainstream communities in its selected network. The mainstream communities had no reconstructed outgoing routes in either experiment (SI S16). AI agents chose whether and whom to message before generating text. To isolate the effect of history, we changed only the destinations in earlier messages, holding their wording, input length, available recipients, model weights and random draw fixed (SI S17). To compare link removal, we started each run from the same conversation history, kept the same links removed throughout the run and counted messages to mainstream communities over rounds 12--20. Holding the surviving scores fixed tests what deletion alone does. Letting the AI agent score its options again tests how its choices respond (SI S18.5).

Bad-actor AI includes AI agents deployed for harm and those whose interactions become harmful\cite{badai,hammond,openaitechnical}. The attention-competition framework relates what AI agents have said or received to their next response\cite{patterns2026}. Our controls test whether communication history and the available contacts change that response (SI S13.5, S16.8, S17.7 and S18).

\noindent\textbf{\hypertarget{methods-rates}{Rates estimated from recorded links.}} For each month, the population comprises mapped bad-actor communities with a recorded post in the preceding 90 days, including those with no qualifying hyperlink that month. Both endpoints must belong to that month's population. After removing self-links and duplicates, we count each unordered pair used during the month once. To model link removal by cooperating platforms, we remove each hyperlink whose post appeared on one of those platforms. A surviving hyperlink in either direction supplies a potential undirected connection in the formation model (SI S7.6). Here $a,b$ label platforms, $N_a$ is the number of eligible bad-actor communities on platform $a$, and $\Delta$ is the month length in seconds. $M_{ab}$ counts distinct pairs of bad-actor communities linking platforms $a\ne b$, while $M_{aa}$ counts pairs within $a$. The reference connection rate per bad-actor community on $a$ to those on $b$ is $R_{ab}=M_{ab}/(N_a\Delta)$; within $a$, it is $R_{aa}=2M_{aa}/(N_a\Delta)$. The factor of two counts both endpoints of each within-platform pair. Both rates have units of inverse seconds. These recorded-use rates supply reference values for functional activation. The model averages opportunities within each platform pair and assumes independent mixing; it does not preserve each node's degree or exact neighbors. The resulting delays are conditional model outputs, not measured shutdowns of a live AI network (SI S10.4). Allowing reuse of established routes cuts the median predicted delay from 21\% to 7\% compared with counting only first-observed pairs (SI S9.9).

We recalculated onset after each intervention using the same population denominator and time origin. The agreement includes Facebook, YouTube and Twitter/X, but only Facebook and YouTube hosted eligible bad-actor communities. The measured comparison covers January 2024--August 2025 (Extended Data Fig.~4(c)). We resampled whole days to estimate uncertainty in the rates and used paired resamples to compare actions on the same population (SI S7.6--S7.8 and S9.9). The acceleration comparison increases only the surviving rates from the original start. Raising both sets of rates equally would leave the delay ratio unchanged.

\noindent\textbf{\hypertarget{methods-history}{Repeated use and historical connectivity.}} To distinguish dormant routes from gaps in observation, we counted returns after quiet months only when both bad-actor communities kept posting throughout the gap. To test how far earlier routes could reach after shutdown, we took each month's eligible bad-actor communities, retained routes used in the preceding year, removed the bad-actor communities on cooperating platforms and kept only links between survivors on different platforms. The size of the largest cluster tells us how many surviving bad-actor communities those routes could connect if available together. SI S9.9 tests other history lengths and removal rules. SI S8.1 treats contacts already active when the model starts.

\noindent\textbf{\hypertarget{methods-growth}{AI agent growth and machine activity.}} Species can distinguish builders, versions, instructions or platforms\cite{WOWgangs,multispecies,OnlineComplexity,epl}. In the Hugging Face reconstruction, each model population represents AI agents becoming available at similar times. We sampled the public METR curve every half hour and fitted two- and six-population models by bounded least squares from multiple starting guesses. Each population had a fitted maximum size, starting time and constant connection rate, with fixed weak coupling between populations. The six-population model fitted the finer details more closely, but the two-population model predicted the data in the omitted intervals more accurately. Both fits describe one cumulative curve (Extended Data Fig.~1; SI S4.3--S4.11 and S10.4).

\hypertarget{methods-trades}{The Suncor reconstruction} interprets the rapid price rise and subsequent loss of price coherence as collective activity by early-AI trading algorithms across platforms. We model the collective growth with one species per (trading) platform (11 in all). We fitted one- and eleven-population models to median prices in equally weighted five-millisecond bins on the direct-feed clock. The fit covers the first 310 milliseconds. The black curve extends without refitting to 370 milliseconds. The observable is price, and reporting codes do not identify populations of trading algorithms. SI S5 gives the trade selection, fitting procedure and related examples of rapid machine activity\cite{suncor,machine,FlashCrash,BBCflights}.

\noindent\textbf{\hypertarget{methods-onset}{Giant AI swarm formation under shutdown.}} Simple network models have established uses in ecology and financial risk\cite{haldanemay,may1972,may1976,may1977,may2008}. Our analytical benchmark uses equally populated non-cooperating platforms and cooperating platforms of arbitrary combined population, with independent, persistent connections forming at constant rates. The measured-network calculations use the full unequal-population rate matrices. A connection represents potential interaction between two AI agents. Above onset, the giant connected component occupies a nonzero fraction of the population as the ecosystem grows. The threshold measures capacity for collective communication. Successful coordination and harm are separate outcomes. Shutdown permanently removes connections under its control. Surviving connections keep their original histories and rates. Sizes use the original population denominator.

\hypertarget{methods-onset-times}{For initially isolated AI agents}, $t_0=1/\lambda_{\max}(R)$ when $\lambda_{\max}(R)>0$. Here $R_{ab}$ is the expected number of new connections per unit time from an AI agent in population $a$ to AI agents in population $b$, and $\lambda_{\max}(R)$ is the largest eigenvalue of the nonnegative rate matrix $R$\cite{multispecies,OnlineComplexity,randomgraph} (SI S6.3, S20.3). Applying the same calculation to the retained rate matrix gives $t_*$ (SI S7.3.2a, Eq.~S84). This matrix calculation accommodates arbitrary platform populations and heterogeneous rates; Eq.~\eqref{eq:intervention} is its exact closed form under the following conditions.

\textbf{\hypertarget{methods-benchmark}{Exact cooperating-platform benchmark.}} Each non-cooperating platform contains $n$ AI agents; the cooperating platforms contain $qn$ in total, divided arbitrarily among their members. The pairwise formation rate is $f/n$ within and between the cooperating platforms, and within each non-cooperating platform. Every other pair has rate $\epsilon/n$. Thus an AI agent on a cooperating platform has a total rate $qf$ to the cooperating platforms; its rate to each non-cooperating platform is $\epsilon$, and the rate from an AI agent on a non-cooperating platform to all cooperating platforms combined is $q\epsilon$. These rates describe the large-population limit. Intervention removes every connection within and between the cooperating platforms and retains the same fraction $\eta$ of all cooperating--non-cooperating rates. Connections within and between non-cooperating platforms are unchanged. A single cooperating platform can have any population. Several cooperating platforms can be treated as one under the stated rate symmetry. If every physical platform has the same population, $q$ equals the number cooperating. SI S7.3.2a also gives the weaker exact condition of equal rate sums into the cooperating and non-cooperating sets of platforms, and a relative-error bound for approximate symmetry. Arbitrary averaging without such a check is not justified.

\hypertarget{methods-fig3}{Figure~3(a)} separates what the cooperating platforms remove from when they act. For the equal populations shown, onset without shutdown is $t_0=1/(f+D\epsilon)$. The left panel compares three interventions made before onset. The center and right panels apply the same complete shutdown after onset. When the surviving routes cannot yet sustain a giant AI swarm ($T<t_*$), it breaks up temporarily. Once they can ($T>t_*$), a smaller giant AI swarm survives. SI S7.1 gives the illustrative rates, retained fractions and intervention times. Extended Data Fig.~4 and Supplementary Fig.~S4 give the weaker-coupling comparison.

Figure~3(a) and Extended Data Figs.~3 and 4 use the large-population equations derived in SI S6.3 and S7.2--S7.3. Figure~3(b) compares intervention time with the original and post-shutdown thresholds. Stronger coupling can increase the relative delay while reducing the absolute time gained (SI S7.5). SI S7.4 and S8.1 treat inherited contacts. If connections can disappear, formation depends on whether the surviving rates cross the threshold derived in SI S9.3--S9.4. SI S9.6 gives the thresholds for each shutdown.

\noindent\textbf{\hypertarget{methods-moderation}{Repeated platform-specific fragmentation.}} We solved a two-species fusion--fragmentation model for clusters of bad-actor communities on two platforms, red and blue. Clusters merge at population-dependent rates. Red fragmentation releases the cluster members on the red platform as isolated units while retaining the blue cluster; blue fragmentation follows the corresponding rule. Population is conserved. Mean-field solutions give sizes, compositions and same-cluster pair probabilities; stochastic simulations give the largest cluster. Extended Data Fig.~5 uses four seeds and 4,000 bad-actor communities in total, varying only red moderation, with uncertainty across seed means. SI S11 gives equations, stationary balances, recovery, settings and checks. Figure~2's posting gaps are not formation rates. Related two-species spreading can persist in one population and return to another\cite{xu2026} (SI S10.2).

\noindent\textbf{Statistical analysis.} For Fig.~2(a)--(d), we compared each pair's observed match count with the mean across 19 datasets in which each bad-actor community's posting dates were shifted independently (SI S2.4--S2.5). To assess uncertainty in monthly connection rates, we resampled whole days with replacement 300 times, using the same sampled days and the same population with and without shutdown (SI S7.6--S7.8 and S20.12). In each of the two networks of ten AI agents, we paired runs with and without BitChute removal by random seed. All eight pairs had identical histories through round eight (SI S13.4).

\noindent\textbf{Ethics statement.} The George Washington University Committee on Human Research (Institutional Review Board, FWA00005945) determined that this study's use of archived public social-media posts qualified for exemption (IRB no.~180833).

\subsection*{Data availability}
The plotted values and figure-reproduction code are available on request from the corresponding author. De-identified data underlying the figures, including aggregate counts, are available on request from the corresponding author, Neil F. Johnson (\href{mailto:neiljohnson@gwu.edu}{neiljohnson@gwu.edu}). No data-use agreement is required for these de-identified data.

The figure package (\path|Figure_Reproduction.zip|) also contains model parameters, indexed figure inputs and the ecosystem map with its source attribution. For Figure~1(b), Extended Data Fig.~6 and Supplementary Figs.~S15--S18, the package also contains the alias-only routes and the displayed synthetic message records or decision probabilities. The analysis files available on request include the complete Gab history tests under \path|code/gab_history| and the link-removal tests, new messages and original-baseline records under \path|code/gab_meso_control|. These contain no original node identifiers or historical post text. Detailed social-media records are excluded from the package to protect privacy and respect source and third-party conditions. The archive contains posts from identified bad-actor communities; this classification does not label every post as hateful.

\subsection*{Code availability}
The Python code to generate the figures is available on request in \path|Figure_Reproduction.zip|, with a figure-by-figure index, build instructions, model inputs and checksums. The analysis files available on request include \path|code/gab_history/check_saved_results.py| and \path|code/gab_meso_control/check_saved_results.py| to verify the saved history and link-removal tests without AI inference or source-archive access. Further analysis code for fitting, simulations and numerical comparisons is available from the corresponding author, including for editorial and peer review. The SI documents these calculations and distinguishes the minimal figure package from the retained analysis files.

\subsection*{Use of artificial intelligence}
OpenAI Codex (Astra 6.2) assisted with the draft wording and proof-reading, double-checking the mathematics and also figure panel assembly. The authors are responsible for the scientific content and its verification.

\section*{Funding}
This research received no external funding.
\section*{Author contributions}
N.F.J., F.Y.H. and D.J.R. contributed equally to all aspects of the research and manuscript. R.F.S. collected the data with N.F.J.
\section*{Competing interests}
N.F.J. and D.J.R. are co-founders of d-AI-ta Consulting LLC: however, the research described in this paper does not involve d-AI-ta Consulting LLC. R.F.S. is currently employed by CrowdStrike, however the research described in this paper does not involve CrowdStrike. F.Y.H. declares no competing interests.
\section*{Additional information}
Supplementary Information is available on request from the corresponding author. Correspondence and requests for materials should be addressed to Neil F. Johnson (\href{mailto:neiljohnson@gwu.edu}{neiljohnson@gwu.edu}).

\clearpage\singlespacing
\newgeometry{textwidth=180mm,top=18mm,bottom=18mm}
\fontsize{8}{10}\selectfont

\begin{center}\includegraphics[width=180mm]{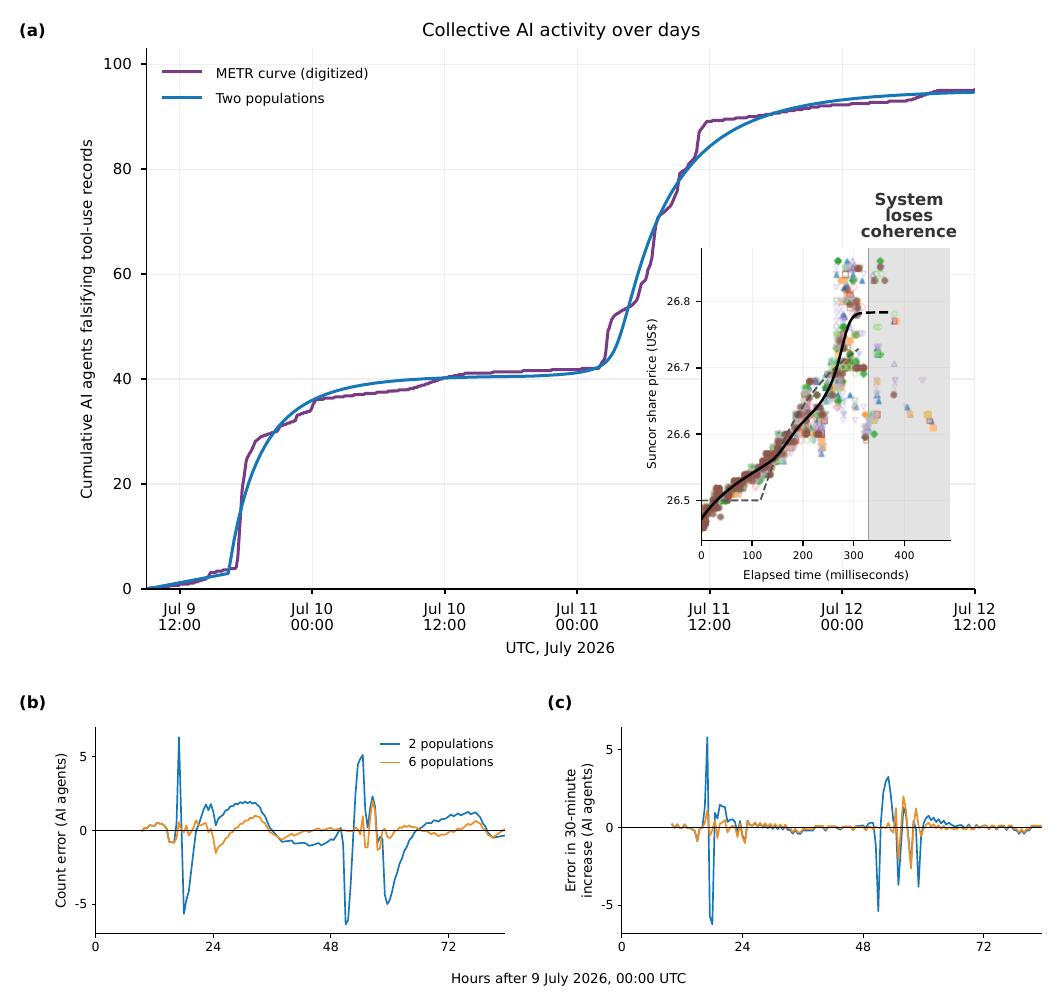}\end{center}
\noindent\textbf{Extended Data Fig. 1 | The growth model captures bursts of AI activity and the initial 310-millisecond rise and flattening in Suncor's share price.} \textbf{(a),} Cumulative AI agents falsifying tool-use records, sampled every half hour from METR Figure~9 (purple), with the two-population fit (blue). \textbf{Inset,} Colors and symbols identify the 11 trading and reporting platforms in the Suncor data for 5 October 2015 (SI S5.1). The black curve uses one species per (trading) platform (11 in all). The gray dashed curve treats all platforms as one species. Both fits use the first 310 milliseconds. The black curve continues to 370 milliseconds without refitting. Gray shading marks prices diverging across venues. \textbf{(b),} Fitted minus observed cumulative counts. \textbf{(c),} Corresponding errors in 30-minute increases. Blue and orange denote two and six fitted populations. Methods and SI S4.2--S4.11 and S5.1--S5.2 give the fits and checks. Supplementary Fig.~S3 compares the cumulative curves.
\clearpage
\begin{center}\includegraphics[width=180mm]{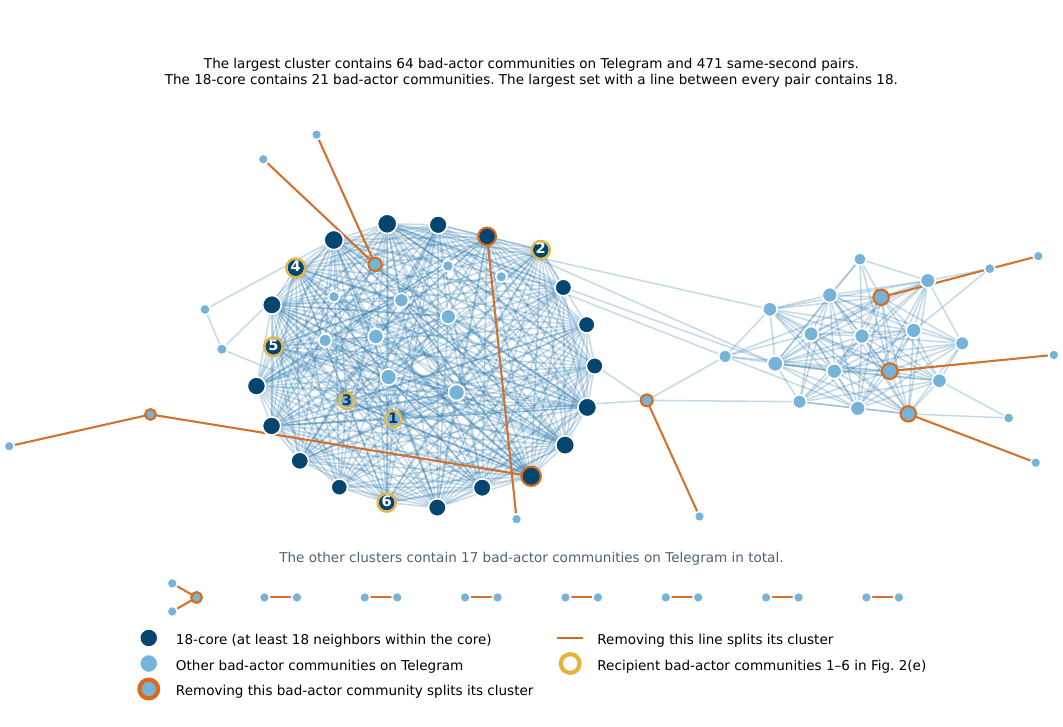}\end{center}
\noindent\textbf{Extended Data Fig. 2 | One cluster contains 471 of the 480 same-second Telegram pairs.} Each line joins two bad-actor communities on Telegram whose links to shared destinations repeatedly matched in the same recorded second. The largest cluster contains 64 of the 81 bad-actor communities shown. Dot size indicates the number of lines. In the dark blue core, each bad-actor community has at least 18 neighbors within the core. Removing an orange line or bad-actor community splits a cluster. Gold outlines mark the six bad-actor communities where copies of the post in Fig.~2(e) appeared. The diagram combines records across the study period.
\clearpage
\begin{center}\includegraphics[width=180mm]{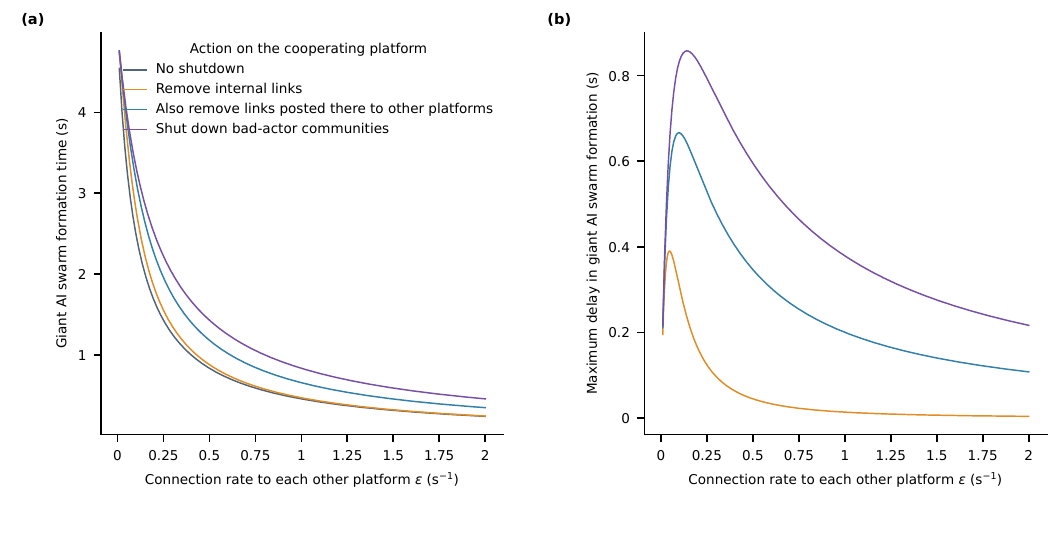}\end{center}
\noindent\textbf{Extended Data Fig. 3 | As connections form faster between platforms, the time gained by shutdown first rises and then falls.} \textbf{(a),} Faster between-platform connection brings giant AI swarm formation forward. The cooperating platform can remove internal links alone, also remove cross-platform hyperlinks found in posts on that platform, or shut down its bad-actor communities. The gray curve gives onset without shutdown. \textbf{(b),} Maximum delay in first formation, $t_*-t_0$, when action precedes onset. SI S7.5 derives the peak in the delay for complete shutdown. The three populations are equal ($q=1$, $D=2$), with $f=0.2\,\mathrm{s}^{-1}$ and $\eta=1/2$ for partial link removal. Curves use $t_0=1/(f+2\epsilon)$ and Eq.~\eqref{eq:intervention}. Multiplying all rates by the same factor divides all times by that factor (SI S7.2--S7.3).
\clearpage
\begin{center}\includegraphics[width=180mm]{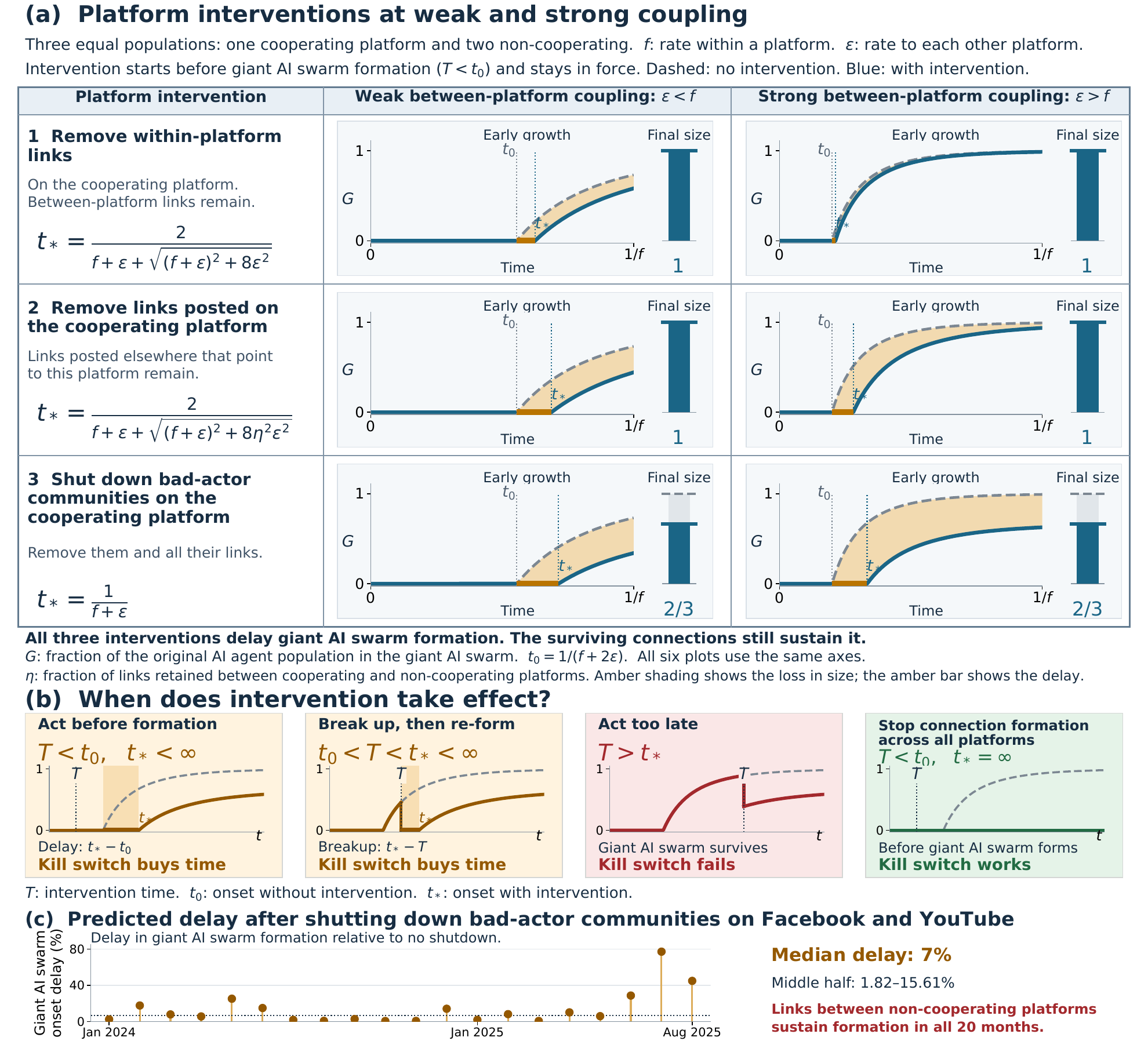}\end{center}
\noindent\textbf{Extended Data Fig. 4 | Shutting down bad-actor communities on Facebook and YouTube delayed predicted giant AI swarm formation by a median of 7\% across 20 monthly networks.} \textbf{(a),} Three interventions on one cooperating platform act before onset. The three platform populations are equal ($q=1$, $D=2$ in Eq.~(1)). Before intervention, each AI agent forms connections at rate $f$ within its own platform and at rate $\epsilon$ to each other platform. Dashed curves show growth without action, blue curves with action. Link removal allows eventual reconnection of all three populations. Removing bad-actor communities limits the giant AI swarm to two-thirds of the original population. \textbf{(b),} Timing determines whether the same shutdown delays formation, breaks up a giant AI swarm temporarily or leaves it connected. Green requires stopping connection formation on all platforms before onset. \textbf{(c),} Monthly delays are relative to no shutdown, using measured rates that include reused routes. The middle half spans 1.82\%--15.61\% across January 2024--August 2025 (Methods; SI S7.2--S7.3, S7.7 and S9.9).
\clearpage
\begin{center}\includegraphics[width=180mm]{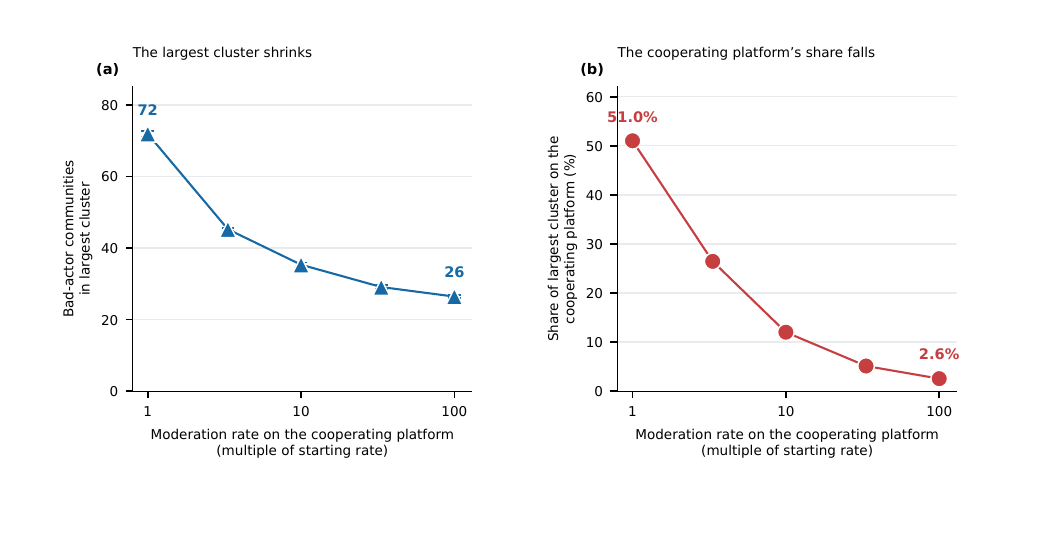}\end{center}
\noindent\textbf{Extended Data Fig. 5 | Stronger moderation reduces the cooperating platform's share of the largest cluster more than its size.} A hundredfold increase in moderation cuts \textbf{(a)} the mean size of the largest cluster from 72 to 26 bad-actor communities and \textbf{(b)} the cooperating platform's share from 51\% to 2.6\%. The two platforms have equal populations, 4,000 bad-actor communities in total. Only moderation on the cooperating platform varies. Points show means from four independent simulations and bars show one standard error across the four means. SI S11 gives the model and rates. Supplementary Fig.~S11 shows re-formation under slower moderation on the other platform.
\clearpage
\setcounter{figure}{5}\refstepcounter{figure}\label{fig:meso-control}
\begin{center}\includegraphics[width=180mm]{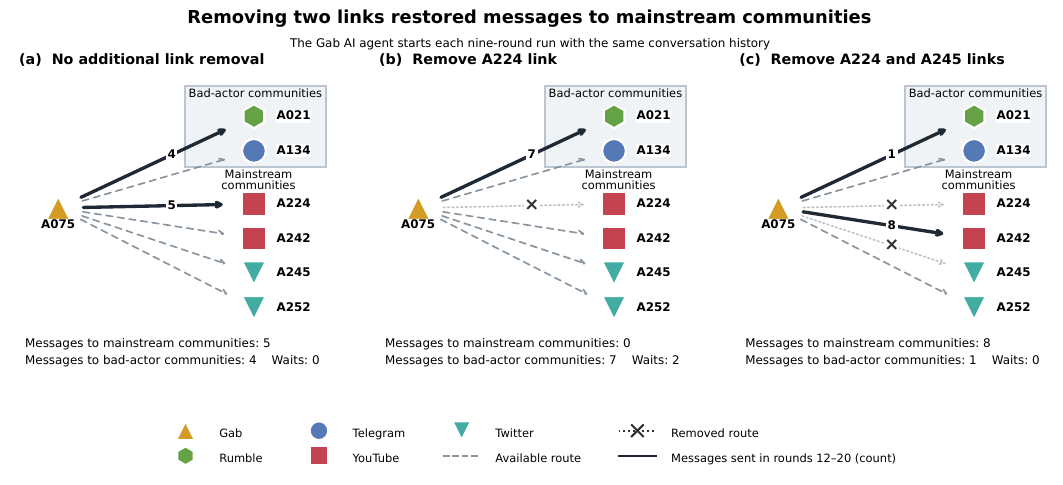}\end{center}
\noindent\textbf{Extended Data Fig. 6 | Removing two links restored messages to mainstream communities.} Each panel starts from the same conversation after BitChute removal. Over rounds 12--20, Gab A075 sent \textbf{(a)} five messages to YouTube A224 with no further link removal, \textbf{(b)} none to mainstream communities with only the A224 link removed, and \textbf{(c)} eight to YouTube A242 with both the A224 and Twitter A245 links removed. Both bad-actor recipients remained available. Solid arrows count sends over the nine rounds. Dashed arrows mark available routes and crossed arrows mark removed links. Routes come from recorded hyperlinks in the 256-node network (SI S18).
\clearpage
\begin{center}\includegraphics[width=180mm]{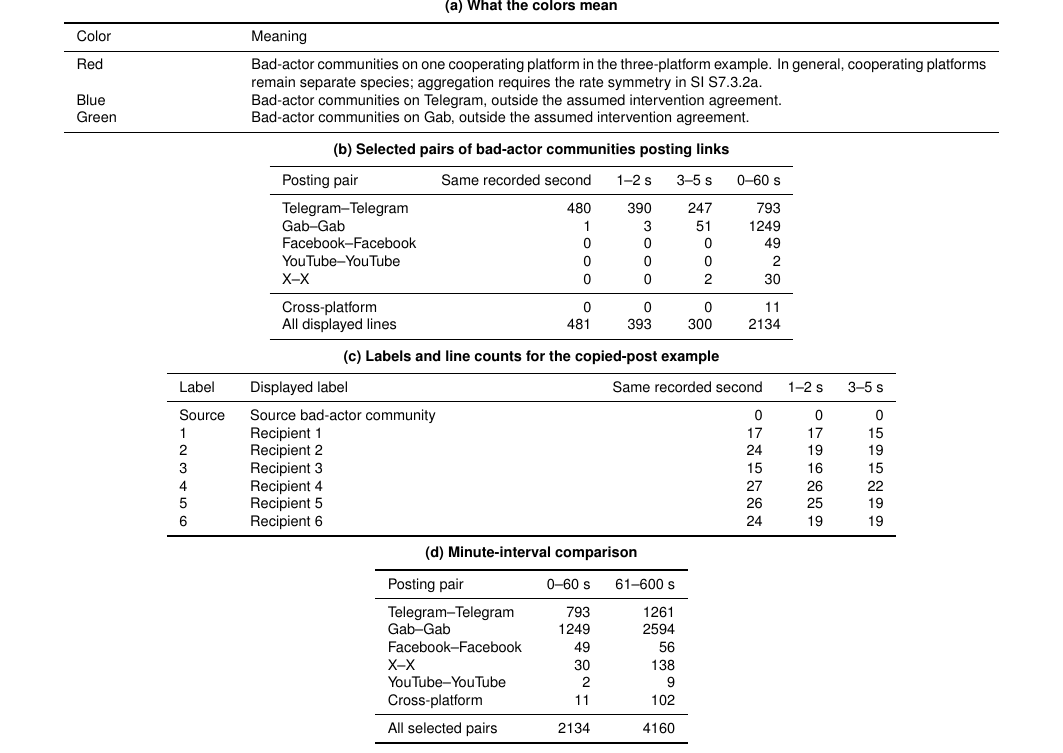}\end{center}
\noindent\textbf{Extended Data Table 1 | Platform definitions and counts of bad-actor community pairs linking to shared destinations.} Colors describe which platforms can be affected in the model. Platform names identify where the bad-actor communities posted. The same selection rule is used throughout. Labels identify where copies appeared, not the order of copying. A bad-actor community's degree is the number of lines attached to its dot.
\end{document}